\RequirePackage{float}
\PassOptionsToPackage{hyperfootnotes=false}{hyperref}
\documentclass[pdflatex,sn-nature]{sn-jnl}%

\setcitestyle{super,open={},close={}}

\usepackage{graphicx}%
\usepackage{multirow}%
\usepackage{amsmath,amssymb,amsfonts}%
\usepackage{amsthm}%
\usepackage[title]{appendix}%
\usepackage{xcolor}%
\definecolor{auditrevision}{RGB}{0,0,0}%
\definecolor{notationrevisionpurple}{RGB}{0,0,0}
\DeclareRobustCommand{\notationrevision}[1]{\textcolor{notationrevisionpurple}{#1}}
\usepackage{textcomp}%

\usepackage{booktabs}%
\usepackage{algorithm}%
\usepackage{algorithmic}
\usepackage{array,booktabs,longtable}
\usepackage{listings}%
\usepackage{etoolbox}%
\makeatletter
\ifdefined\@make@specialcolbox
  \providecommand*{\@makespecialcolbox}{\@make@specialcolbox}
\fi
\appto\ps@headings{\let\@oddhead\@empty\let\@evenhead\@empty}
\AtBeginEnvironment{figure}{\addtolength{\abovecaptionskip}{12bp}}
\patchcmd{\@maketitle}{\vskip24pt}{\vskip\dimexpr24pt-13.5bp\relax}{}{\PackageError{manuscript}{Unexpected affiliation spacing}{Use the supplied sn-jnl class.}}
\patchcmd{\@maketitle}{Corresponding author(s). E-mail(s):}{Corresponding author. Email:}{}{\PackageError{main}{Could not update corresponding-author wording}{Check the sn-jnl title-page macro.}}
\makeatother
\newcommand{\suppref}[1]{Supplementary Section~\ref*{supp-#1}}
\newcommand{\suppfigref}[1]{Supplementary Fig.~\ref*{supp-#1}}
\floatstyle{plain}
\newfloat{extendeddata}{p}{loed}
\floatname{extendeddata}{Extended Data Fig.}
\newcommand{\figref}[2][]{Fig.~\hyperref[#2-top]{\ref*{#2}}#1}
\newcommand{\Figref}[2][]{Figure~\hyperref[#2-top]{\ref*{#2}}#1}
\newcommand{\extdatafigref}[1]{Extended Data Fig.~\hyperref[#1-top]{\ref*{#1}}}

\theoremstyle{thmstyleone}%
\theoremstyle{thmstyletwo}%
\theoremstyle{thmstylethree}%

\unnumbered%
\begin{document}

\title[Bootstrap NO]{{Bootstrap Neural PDE Solvers for Efficient Simulation of Magnetically Confined Plasmas}}

\author[1]{\fnm{Ruiqi} \sur{Feng}}
\equalcont{These authors contributed equally to this work.}
\author[2]{\fnm{Xinan} \sur{Dai}}
\makeatletter
\g@addto@macro\artauthors{$^{\ddagger}$}
\makeatother
\equalcont{These authors contributed equally to this work.}
\author[1]{\fnm{Tao} \sur{Zhang}}
\equalcont{These authors contributed equally to this work.}
\author[1,3]{\fnm{Hanxiao} \sur{Zhang}}
\author[4]{\fnm{Zhengxiong} \sur{Wang}}
\author[2]{\fnm{Feng} \sur{Xu}}

\author*[1,5]{\fnm{Tailin} \sur{Wu}}\email{wutailin@westlake.edu.cn}
\renewcommand{\corrauthemail}{\href{mailto:wutailin@westlake.edu.cn}{wutailin@westlake.edu.cn}}

\affil[1]{\orgdiv{School of Engineering}, \orgname{Westlake University},
  \orgaddress{\city{Hangzhou}, \country{China}}}
\affil[2]{\orgdiv{College of Future Information Technology}, \orgname{Fudan University},
  \orgaddress{\city{Shanghai}, \country{China}}}
\affil[3]{\orgname{Westlake Institute for Advanced Study},
  \orgaddress{\state{Hangzhou}, \country{China}}}
\affil[4]{\orgdiv{School of Physics}, \orgname{Dalian University of Technology},
  \orgaddress{\city{Dalian}, \country{China}}}

\affil[5]{\orgname{Uniforce AI}, \orgaddress{\city{Shanghai}, \country{China}}}
\abstract{In magnetic-confinement fusion, predicting turbulent, high-dimensional kinetic behavior of plasma is central to both device operation and physics research. Yet, traditional numerical simulation is prohibitively costly here. Neural surrogates could have accelerated these predictions, but that cost leaves them data-starved. Physics-informed neural operators offer a data-free alternative, with the governing equation providing the training signal. However, equation supervision alone does not yield physically consistent input fields, forcing a trade-off between capacity and distribution shift in long-horizon evolution. We introduce bootstrap training for neural operators that simulate plasma dynamics. It combines a flow-based generative model with a self-evolving mechanism to generate training fields, with the equation residual providing supervision. This eliminates the need for costly paired data while still controlling distribution shift by training on diverse, physically consistent fields. Across four plasma-modeling problems spanning different neural architectures, bootstrap training achieves a better trade-off between training cost and prediction error. Notably, it is the first to train a neural surrogate without data for a five-dimensional gyrokinetic simulation, opening new opportunities for fusion-plasma simulation and beyond.}
\maketitle
\enlargethispage{7.39258pt}
\begingroup
\renewcommand{\thefootnote}{\ensuremath{\ddagger}}
\footnotetext{\enspace Xinan Dai contributed to this work during his internship at Westlake University.}
\endgroup

\section{Introduction}\label{sec:intro}
Simulating the temporal evolution of plasma is central in scientific inquiries and practical engineering applications in magnetically confined nuclear fusion \cite{doi:10.1126/science.281.5384.1835}.
To overcome the computational cost bottleneck of numerical simulators, recent research on neural surrogate models \cite{Zanisi2025DATAEFFICIENTDT} skips costly fusion plasma simulation and outputs selected physical quantities.
Neural operators (NOs) \cite{li2020fourier,lu2021learning,kovachki2023neural} further learn efficient functional mappings with spatiotemporal features, and pioneering works such as GyroSwin \cite{paischer2025gyroswin} have been applied to high-dimensional plasma turbulence simulation \cite{galletti2026shortcut}.
Once trained, a neural operator can advance a field much faster than a numerical solver, but generating training trajectories can dominate the computational cost \cite{lam_learning_2023,bi_accurate_2023}.
Neural surrogates demand data, whereas high-fidelity data comes from expensive numerical solvers.
This is particularly acute for fusion plasma, where high-dimensional turbulence is frequently present.

The data needed for neural operator training conceptually consist of two parts: the current field $u_t$ as the input and the evolved field $u_{t+\Delta t}$ as the training label.
Physics-informed training reduces the need for the label $u_{t+\Delta t}$ by computing the equation residual between the input $u_{t}$ and the neural-predicted $\tilde{u}_{t+\Delta t}$ \cite{raissi2019physics,li2024physics,pestourie2023physics}.
A physics-informed neural operator (PINO) based on a Fourier neural operator (FNO) \cite{li2024physics} shows that combining equation residual with data loss improves physical consistency, and PEDS \cite{pestourie2023physics} leverages low-fidelity numerical solvers to save the training cost.
Notably, based on DeepONets \cite{lu2021learning}, PI-DeepONet \cite{wang2021learning} proposes to learn the operator mapping from $u_t$ to $u_{t+\Delta t}$ with an equation residual, alleviating paired data requirements.
These methods may reduce the cost of acquiring the label $u_{t+\Delta t}$, but they cannot determine the input $u_t$ and often randomly generate it from a prescribed initial condition distribution \cite{WANG2023long} or an artificial Gaussian random field (GRF) \cite{wang2021learning,li2024physics}.
These $u_t$ are typically substantially different from complicated physical fields.
Therefore, physics-informed training addresses the requirement for label data $u_{t+\Delta t}$ in neural operator training, but the input $u_t$ remains an often overlooked problem.

It is, however, important for the training input data $u_t$ to match those in testing \cite{vinuesa_enhancing_2022,kochkov_2021_machine,mcgreivy_weak_2024}.
During neural operator long-horizon rollouts, $u_t$ can cover multiple physical regimes with drastically different physical fields, including the emergence of instability from small perturbations, dynamics governed by spatially coherent eigenmodes, and chaotic turbulence \cite{doi:10.1126/science.281.5384.1835,li2020multi,artigues2025accelerating}.
Training $u_t$ must cover such inference-time visitation distributions to mitigate distribution shift.
However, in plasma simulations, such $u_t$ are either expensive to obtain from high-fidelity numerical simulations or of low quality from highly noisy or even corrupted partial measurements in experiments.
Thus, the data cost of neural operators reduces to two requirements: supervision cheaper than data labels, and inputs that cover the test-time visitation distribution.

Several attempts aim to give the desired $u_t$.
Active learning \cite{musekamp2025active,pickering_discovering_2022} has also been leveraged to identify the best training data to improve coverage but still involves expensive query calls to the numerical solver.
RAMS \cite{ouyang2025rams} adversarially finds challenging input $u_t$ where the model makes predictions with larger equation violations.
This sampling strategy prioritizes high-residual inputs without
explicitly tracking the visited states during dynamical evolution.
LPSDA \cite{brandstetter2022lie} expands existing solution datasets through inherent symmetries under the equation constraint.
However, it is constrained by the available trajectories
and the symmetries admitted by the PDE.

Another notable direction is to synthesize more diverse data using generative models such as diffusion or flow matching \cite{lipman2023flow,ho2020denoising}.
These methods \cite{lu2023SynthER,yang2024atradiff} generate the input data ($u_{t}$ in our setting) and label ($u_{t+\Delta t}$ in our setting) simultaneously, thereby claiming to increase the amount and diversity of training data.
However, whether the synthetic label as the supervisory signal is beneficial remains controversial \cite{shumailov2024ai,lee2024gta}.
A generative teacher trained on the same scarce data cannot invent supervisory information beyond what the data already contains while its errors are passed to the student, likely leading to self-degradation.

Therefore, we propose the Bootstrap Training framework.
It generates training inputs through the neural operator’s own rollouts, optionally initialized by a generative model, and uses physics residuals to provide external supervision and guard against model collapse.
We gradually extend these rollouts to cover the distribution of states encountered at inference.
The framework thus addresses the coupled requirements of inexpensive supervision and coverage of the test-time visitation distribution.

Like conventional unrolled training~\cite{kochkov_2021_machine,lam_learning_2023}, bootstrap training exposes neural operators to their own predictions through autoregressive rollouts.
A key challenge, however, is to obtain diverse initial conditions for these rollouts, particularly when the initial-state distribution is known only through a few examples.
To address this challenge, our framework can leverage conditional flow matching (CFM) to learn the initial-state distribution and generate diverse starting fields.
Furthermore, by randomly sampling states from a replay buffer that pools multiple rollout trajectories, bootstrap training reduces temporal correlations between training inputs.

We test bootstrap training across multiple plasma simulation problems ranging from production-scale high-fidelity plasma microturbulence simulations to nonlinear 5-dimensional gyrokinetic simulations.
Bootstrap reduces training cost by orders of magnitude while maintaining or improving the inference accuracy and latency over data-driven or physics-informed training.

\begin{figure}[t]
\centering
\phantomsection\label{fig:overview-top}
\begingroup
\setlength{\unitlength}{\dimexpr\linewidth/2336\relax}%
\begin{picture}(2336,1993)
\put(0,0){\includegraphics[width=\linewidth]{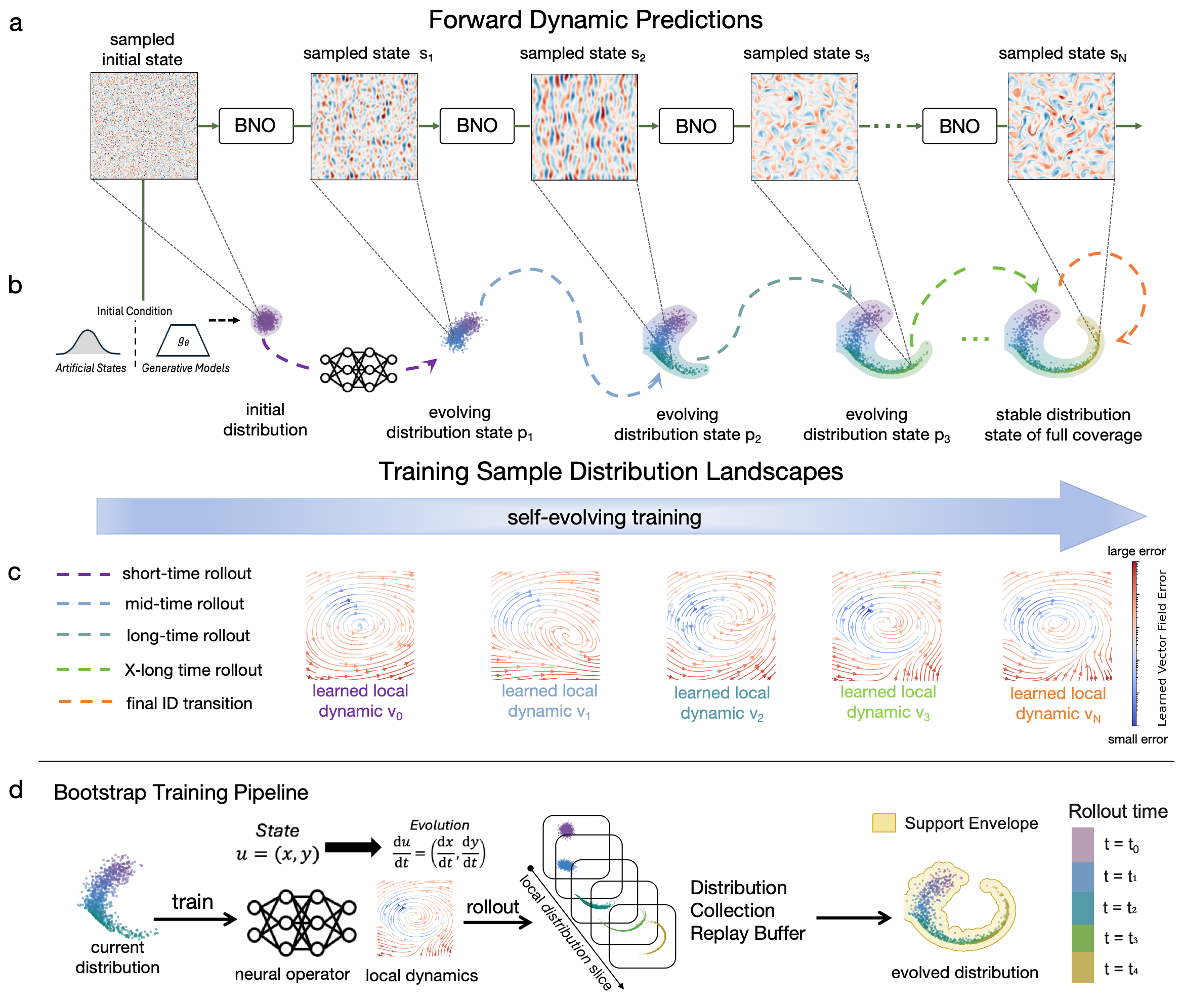}}%
\put(101,398){\color{white}\rule{520\unitlength}{52\unitlength}}%
\put(108,412){\normalfont\sffamily\fontsize{6.65}{8}\selectfont Bootstrap Training}%
\end{picture}%
\endgroup
\caption{Schematic illustration of the bootstrap neural operator (BNO). \textbf{a}, Forward dynamic predictions. Autoregressive rollout of the bootstrap neural operator $\mathcal{N}_\theta$ proceeds from artificial or generated initial conditions to evolve physical states sampled from the evolving distribution. \textbf{b}, Distribution evolving. Though barely overlapping at initialization, the self-generated training distribution progressively covers rollout-visited states during training, allowing the operator to attain stable long-horizon rollouts via increasingly realistic inputs. \textbf{c}, Local dynamics evolving. Across rollouts of varying durations, the learnable local dynamics vary and exhibit spatially distinct error patterns. \textbf{d}, Rollout and replay. A teacher operator, which is an exponential moving average (EMA) copy of the student $\mathcal{N}_\theta$, runs gradient-free rollouts to populate the replay buffer with visited states. The student is trained on buffer samples \textcolor{black}{using the physics loss $\mathcal L_{\mathrm{phy}}$ derived from the equation residual, without precomputed next-state labels}, and the buffer is periodically refreshed.}
\label{fig:overview}
\end{figure}

\section{Results}\label{sec:results}
\subsection{Overview}\label{subsec:overview}
In \figref{fig:overview}, the operator advances a field $u$ governed by the evolution equation
\begin{align}
    \partial_t u = \mathcal{F}(u), \quad
    \mathcal{B}(u) = 0 \text{ on }\partial\Omega, \quad
    u(\cdot,0) = u_0 \text{ in }\Omega,
\end{align}
where $x\in \Omega$ and $t\in [0,T]$ define the solution domain, and $u(\cdot,t): \Omega \to \mathbb{R}^{d}$ is a physical state with $d$ different scalar physical fields.
We write the physical state at time $t$ as $u_t(x)$ and denote the exact time-$\tau$ solution operator by $\mathcal{N}$, so that $u_{t+\tau}=\mathcal{N}(u_t)$.
The neural operator $\mathcal{N}_\theta$ learns this one-step map and is applied autoregressively, $\hat u_{t+\tau}=\mathcal{N}_\theta(\hat u_t)$.

Given an initial-condition distribution $\mathcal{P}_0$ either defined through prescribed parameters or a generative model trained on available data, evolving each sample by time $t$ forms the push-forward distribution $\mathcal{P}_{t}=(\mathcal{N}_t)_\sharp\,\mathcal{P}_0$, where $\mathcal{N}_t$ is the exact time-$t$ solution operator.
The time average along the trajectory defines the visitation distribution $\mathcal{P}_{[0,t]} = \mathbb{E}_{s\sim U(0,t)}[\mathcal{P}_{s}]$, on which the learned operator is evaluated.
The bootstrap neural operator extends the training distribution from $\mathcal{P}_0$ towards $\mathcal{P}_{[0,t]}$ using model-generated rollouts instead of trajectories from a numerical solver.
The governing equations supply the targets at these states, so generating each input does not require integrating the numerical solver from the initial condition.

At training stage $r$, the current model is rolled out for $K_r$ steps. For $j=0,\ldots,K_r$, let $\widehat{\mathcal{P}}^{(r)}_{\notationrevision{j\tau}}=(\mathcal{N}_{\theta_r}^{j})_\sharp\mathcal{P}_0$ denote its marginal distribution \notationrevision{at time $j\tau$}. These marginals define the model-induced visitation distribution
\begin{equation}
\widehat{\mathcal{P}}^{(r)}_{[0,K_r\tau]}
=\frac{1}{K_r+1}\sum_{j=0}^{K_r}\widehat{\mathcal{P}}^{(r)}_{\notationrevision{j\tau}}.
\end{equation}
The rollout horizon $K_r$ grows during training.
We use these visited states as training inputs and optimize the PDE residual on them.
The error bounds below quantify how fitting visited states changes error accumulation.
Additionally, a replay buffer mechanism is designed to stabilize training by decreasing the correlation between samples in the training distribution.
For the models that predict finite time steps, the teacher generates rollouts with an exponential moving average (EMA) of the student weights.

\Figref{fig:overview} shows how the operator advances the fields (a), how the sampled distribution changes (b) and how local errors evolve (c). In panel \textbf{d}, the teacher adds states to the replay buffer and the student samples them during training. The \hyperref[sec:methods]{Methods} section describes the updates. We give the simulation settings in \suppref{sec:si-hw-diagnostics}, \suppref{sec:si-vp-diagnostics} and \suppref{sec:si-f5-experiments}.

\subsection{Error bounds}

Here, we compare a bootstrap model with a model trained only on initial states. Both have the same one-step error bound $\varepsilon$ on $\mathcal P_0$. If the final bootstrap model maintains this accuracy on each distribution it visits through step $K-1$, the assumptions in \suppref{sec:si-rollout-bounds} give
\begin{align}
\underbrace{W_2(\widehat{\mathcal{P}}^{\mathrm{B}}_{\notationrevision{K\tau}},\mathcal{P}_{\notationrevision{K\tau}})}_{\textnormal{bootstrap}}
&\le \sum_{j=0}^{K-1}L^{K-1-j}\,\varepsilon,
\label{eq:main-bootstrap-bound}\\
\underbrace{W_2(\widehat{\mathcal{P}}^{\mathrm{I}}_{\notationrevision{K\tau}},\mathcal{P}_{\notationrevision{K\tau}})}_{\textnormal{initial-only}}
&\le \sum_{j=0}^{K-1}L^{K-1-j}
\sqrt{\varepsilon^2+\Lambda D_j}.
\label{eq:main-initial-bound}
\end{align}
Here $\varepsilon$ bounds the root-mean-square one-step error, including discretization error. $\mathcal P_{\notationrevision{K\tau}}$ and $\widehat{\mathcal P}^{\mathrm B/\mathrm I}_{\notationrevision{K\tau}}$ are exact and predicted state distributions \notationrevision{at time $K\tau$}; $W_2$ is their Wasserstein-2 distance. $L$ describes dynamical error amplification, $\Lambda$ bounds the sensitivity of squared one-step error to its input, and $D_j=W_2(\widehat{\mathcal P}^{\mathrm I}_{\notationrevision{j\tau}},\mathcal P_0)$ measures the initial-only model's distribution shift.

Both bounds use the same dynamical weights. Successful bootstrap fitting removes the explicit shift penalty from the upper bound. \suppref{sec:si-rollout-bounds} gives the residual calibration and proof.

\subsection{\textcolor{auditrevision}{Hasegawa--Wakatani model}}\label{subsec:hw}

\begin{figure}
    \centering
    \phantomsection\label{fig:hw-top}
    \includegraphics[width=\linewidth,height=0.77\textheight,keepaspectratio]{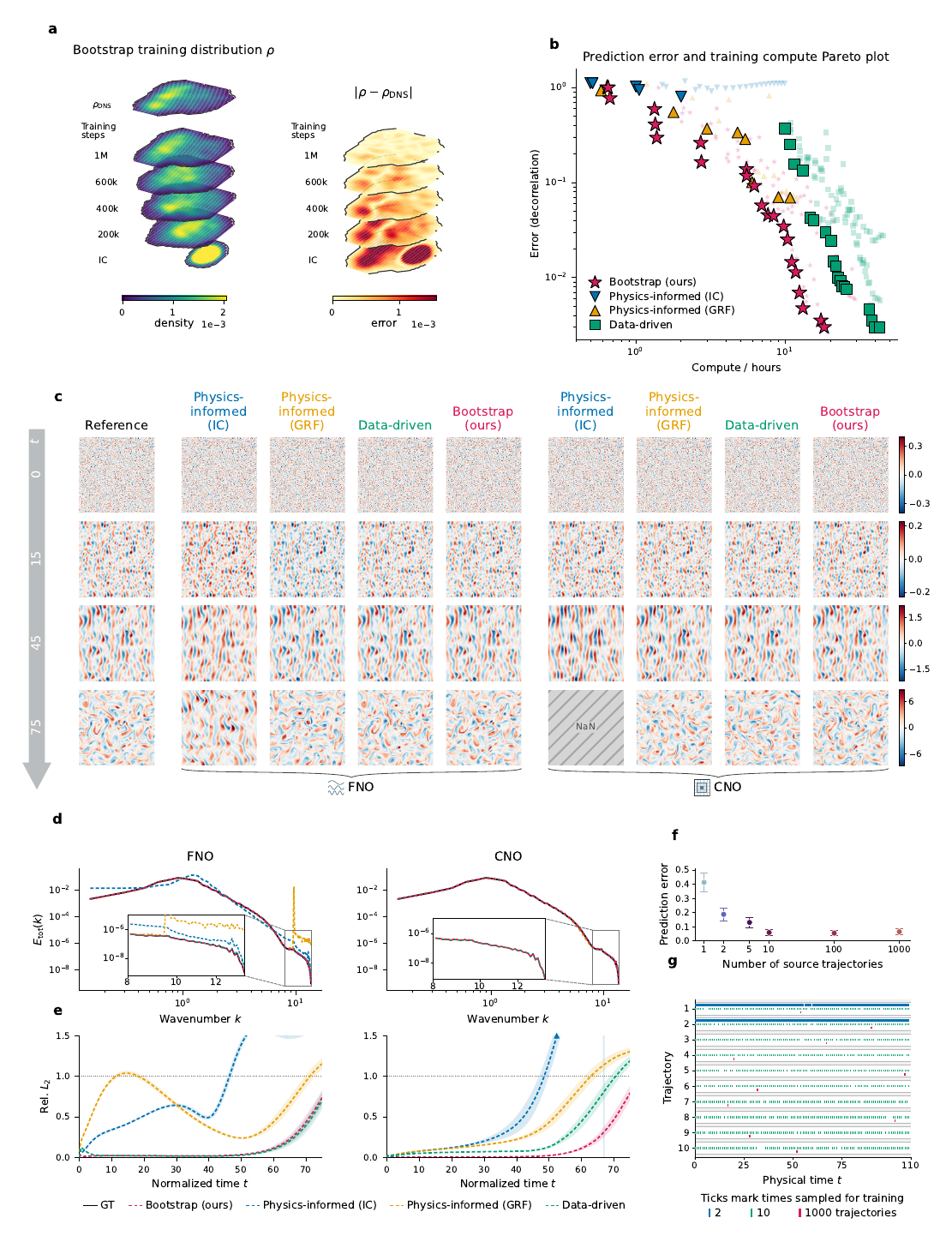}
    \caption{\textbf{Hasegawa--Wakatani equation.}
    \textbf{a}, Training distribution $\rho$ at successive stages of training and its difference from the reference distribution $\rho_{\mathrm{DNS}}$, visualized by t-SNE after projection onto 50 principal components.
    \textbf{b}, Accuracy--cost comparison; solid markers denote each method's Pareto frontier.
    \textbf{c}, Vorticity snapshots comparing FNO and CNO predictions with the reference.
    \textbf{d}, Total energy spectra for FNO (\textcolor{auditrevision}{left}) and CNO (\textcolor{auditrevision}{right}); insets show high wavenumbers.
    \textbf{e}, Relative $L_2$ error versus time for FNO (\textcolor{auditrevision}{left}) and CNO (\textcolor{auditrevision}{right}).
    \textbf{f}, Oracle diversity control with $1000$ base training pairs: density decorrelation at $t=60$ versus the number of solver-generated source trajectories. Error bars show $\pm1$ sample standard deviation across $100$ evaluation trajectories for one fixed trained model per condition.
    \textbf{g}, Training-input times for the $2$-, $10$- and $1000$-trajectory conditions; the latter shows ten example trajectories.
    }
    \label{fig:hw}
\end{figure}

We first train neural operators to solve the Hasegawa--Wakatani (HW) equation for drift-wave turbulence.
\textcolor{auditrevision}{We use the original HW resistive coupling $\alpha(\phi-n)$ with $\alpha=\kappa=1$.}
It can describe instability in magnetized plasma that grows from initial small perturbations, \textcolor{auditrevision}{forms elongated structures}, and finally saturates in turbulent states.
In this system, the visitation distribution is rich and difficult to obtain, since drastically different physical regimes are included.

The HW equation evolves the density fluctuation $n$ and the vorticity $\zeta$ following
\begin{align}
\partial_t \zeta + \{\phi,\zeta\}
&= \phi-n + \nu\nabla^6\zeta,\\
\partial_t n + \{\phi,n\}
&= \phi-n - \partial_y \phi + D\nabla^6 n,
\end{align}
where $\{a,b\} = \frac{\partial a}{\partial x}\frac{\partial b}{\partial y}-\frac{\partial a}{\partial y}\frac{\partial b}{\partial x}$ is the Poisson bracket expressing the advection term, $\phi$ is the electrostatic potential following $\zeta=\nabla^2\phi$.
The sixth-order terms supply numerical small-scale dissipation. This order follows the HW2D reference implementation~\cite{greif2023hw2d} and is also used in HW simulations by Artigues et al.~\cite{artigues2025accelerating}.
\textcolor{auditrevision}{The simulations use a $128\times128$ periodic grid with $\nu=D=5\times10^{-5}$. The initial vorticity and density perturbations are sampled independently from zero-mean Gaussian white noise with standard deviation $0.1$ in the solver's dimensionless variables. We evaluate autonomous rollouts up to normalized time $t=75$, covering instability growth and subsequent nonlinear evolution.}

We evaluate bootstrap training using Fourier neural operator (FNO)~\cite{li2020fourier}, convolutional neural operator (CNO)~\cite{raonic2023convolution} and U-Net-enhanced Fourier neural operator (U-FNO)~\cite{wen2022ufno} backbones. \Figref{fig:hw} compares FNO and CNO, and \extdatafigref{fig:ed-hw-architectures} shows the diagnostics for all three architectures. Bootstrap training outperforms the corresponding physics-informed baselines across these architectures, demonstrating consistent benefits across the tested backbones. Within each architecture, the backbone configuration is held fixed across training methods for a fair comparison. Detailed experimental settings, \textcolor{auditrevision}{including the number of optimization updates, source trajectories and sampled training states}, are provided in \suppref{sec:si-hw-diagnostics}.

We use a fully GPU-parallel numerical solver to simulate the HW equation, which allows a fair efficiency comparison between bootstrap training and conventional data-driven training of the neural operator baseline.
For conventional physics-informed neural operators, we need to artificially construct the training distribution, for which we implemented two variants.
The first physics-informed (GRF) is a Gaussian random field as in \cite{wang2021learning,li2024physics}. The GRFs for the two fields $\zeta$ and $n$ have different spatial correlations and scales tuned according to the equation, and we also allow correlation between the two fields to reflect their phase correlation.
The second physics-informed (IC) uses the initial condition distribution as in \cite{WANG2023long}, which in this case is the Gaussian distribution. Physics-informed (IC) omits bootstrap rollouts and therefore serves as an ablation of the proposed training mechanism.

As displayed in \Figref[(a)]{fig:hw}, the training dataset $\rho$ of bootstrap training at different training steps and the state distribution $\rho_{\text{DNS}}$ computed by the numerical simulator are compared. We perform t-SNE on the first 50 principal component projections of $1000$ randomly sampled snapshots.
The results show that bootstrap training effectively extends the training distribution to match the test distribution with rich spatial features.

\Figref[(b)]{fig:hw} compares rollout accuracy with the total time spent generating training data and fitting each model. Bootstrap requires $18.2$ hours, compared with $42.6$ hours for data-driven NO (including $9.2$ hours for generating training trajectories), giving a $2.34\times$ speedup.

Across the full sweep, bootstrap models form most of the joint Pareto frontier between approximately $0.7$ and $18.2$ hours, offering favorable cost--accuracy trade-offs relative to both physics-informed and data-driven training.
The vorticity field $\zeta$ is visualized in \Figref[(c)]{fig:hw}, where the bootstrap-trained model accurately predicts in the initial instability growth phase and preserves phase correlation with the ground truth (GT) result until $t=75$.
The corresponding particle-flux profiles are provided in \suppref{sec:si-hw-diagnostics}.

The energy spectra and relative $L_2$ errors in \figref[d,e]{fig:hw} provide complementary accuracy diagnostics.
In the plotted CNO case, the physics-informed (IC) method fails before $t=75$, and its energy spectrum is thus not plotted.
With all tested backbones, bootstrap shows smaller relative $L_2$ error in long rollouts and smaller spectral error than physics-informed baselines. For the CNO backbone, bootstrap even exhibits a lower relative $L_2$ error than its data-driven baseline. These accuracy comparisons complement the $2.34\times$ reduction in the combined time for data generation and training measured for FNO in \figref[b]{fig:hw}.

We propose that bootstrap improves rollouts partly by training the operator on more diverse dynamical states and thus a more covered visitation distribution.
To test whether access to more varied trajectory states can improve learning, we make a controlled test with solver-generated states and targets (\figref[f,g]{fig:hw}; \suppref{sec:si-hw-diagnostics}). With the FNO architecture, $1000$ base training pairs and other configurations are held fixed, while spreading the pairs across different numbers of trajectories changes the correlation between training pairs.
The results show that sampling from 10 trajectories instead of one reduces the density prediction error at $t=60$, measured by decorrelation, from $0.413$ to $0.059$.
These results support training-state diversity as a plausible contributor to bootstrap’s gains.

\subsection{\textcolor{auditrevision}{Four-dimensional Vlasov--Poisson system}}\label{subsec:vp}

\begin{figure}
    \centering
    \phantomsection\label{fig:vp-top}
    \includegraphics[width=1\linewidth]{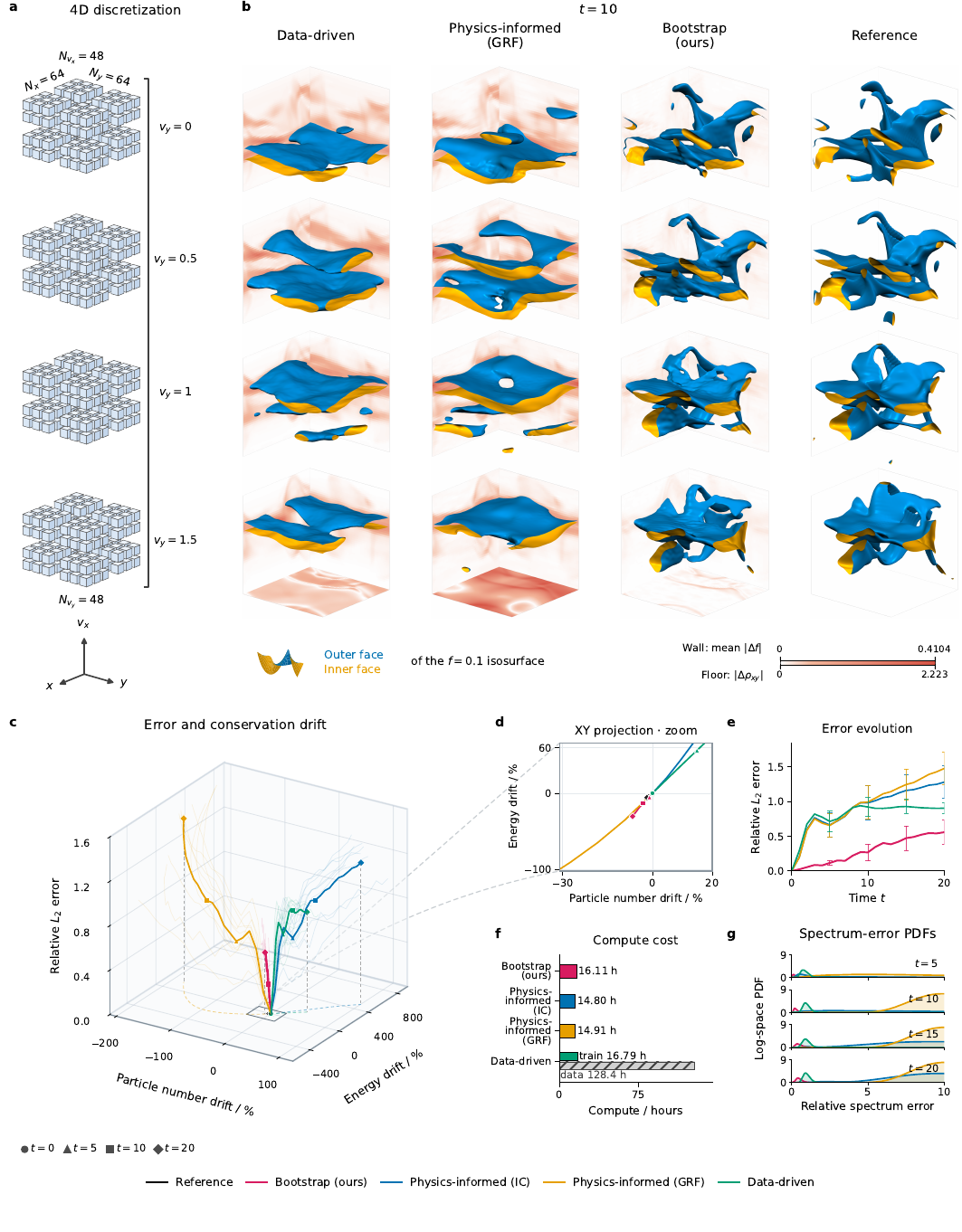}
    \caption{\textbf{Four-dimensional Vlasov--Poisson predictions and training cost.}
    \textbf{a}, Discretization of the four-dimensional phase space.
    \textbf{b}, The $f=0.1$ isosurfaces at $t=10$ on four velocity slices, $v_y=0,0.5,1,1.5$. Wall and floor colours show the mean absolute distribution-function error and the absolute spatial-density error, respectively.
    \textbf{c}, Joint evolution of relative $L_2$ error, particle-number drift and total-energy drift over ten test trajectories. Thin curves show individual trajectories and thick curves show their means; markers indicate $t=0,5,10,20$.
    \textbf{d}, Enlarged projection onto the two conservation-drift axes.
    \textbf{e}, Mean relative $L_2$ error, with error bars showing one sample standard deviation over the ten trajectories.
    \textbf{f}, Model-training and numerical data-generation costs for runs with $10^5$ optimization updates.
    \textbf{g}, Distributions of relative error in the spatial power spectrum of total-energy density over the ten trajectories at $t=5,10,15,20$. Densities are estimated in $\log_{10}$ error coordinates and displayed against relative error. The error definitions, model selection criterion and training times are given in \suppref{sec:si-vp-diagnostics}.
    }
    \label{fig:vp}
\end{figure}

We next increase the problem dimension from the two-dimensional HW fields to a four-dimensional Vlasov--Poisson system, which evolves a collisionless electron distribution in two spatial and two velocity coordinates. Phase mixing creates increasingly fine structure in velocity space, making this a demanding test of both rollout accuracy and the cost of generating training data.

We use the Vlasov--Poisson system:
\begin{align}
     &\frac{\partial f}{\partial t}
      + \mathbf{v} \cdot \nabla_{\mathbf{x}} f
      + \frac{q\mathbf{E}}{m} \cdot \nabla_{\mathbf{v}} f = 0,\\
     & \mathbf{E} = -\nabla_{\mathbf{x}}\phi, \quad \nabla_{\mathbf{x}}^2\phi
      = -\frac{q}{\epsilon_0}\left(\int f\,\mathrm{d}^2v-n_0(t)\right),
      \qquad \langle\phi\rangle_{\mathbf{x}}=0.
      \label{eq:vp-poisson}
\end{align}
Here $f(\mathbf{x}, \mathbf{v}, t)$ is the electron distribution function on
the four-dimensional phase space $(x, y, v_x, v_y)$. The electric field $\mathbf{E}$ is generated by the electrons and a uniform neutralizing ion background of density $n_0$. $q = -e$ is the electron charge, $m$ is the electron mass, and $\epsilon_0$ is the vacuum permittivity.
In the periodic Poisson solve, $n_0(t)=\langle\int f\,\mathrm{d}^2v\rangle_{\mathbf{x}}$
is the spatial mean electron density at time $t$.

The operator acts on a $64\times64\times48\times48$ phase-space grid, ordered as $(x,y,v_x,v_y)$, with approximately $9.44\times10^6$ cells and advances the state by $\Delta t=0.1$ through $t=20$. We compare bootstrap, data-driven and the two physics-informed training methods using four-dimensional FNOs. Bootstrap and both PINO baselines use the same loss based on numerical increments but sample their training inputs differently.

\textcolor{auditrevision}{Initial distributions are mixtures of two Maxwellians, with details given in the \hyperref[subsec:eval]{Evaluation subsection of Methods}.}

{\color{auditrevision}
We define the particle number and total energy as
\begin{equation}
\begin{aligned}
N(t)&=\int f\,\mathrm d^2x\,\mathrm d^2v,\\
H(t)&=\int\left[\int\tfrac12m|\mathbf v|^2f\,\mathrm d^2v
+\tfrac12\epsilon_0|\mathbf E|^2\right]\mathrm d^2x.
\end{aligned}
\label{eq:vp-conserved-quantities}
\end{equation}
Their plotted drifts are $100[N(t)/N(0)-1]$ and $100[H(t)/H(0)-1]$. The spatial power spectrum is computed from the total-energy density $W(\mathbf x,t)$, the spatial integrand defining \hyperref[eq:vp-conserved-quantities]{$H(t)$}, with the Fourier transform, shell sums and averages defined in \suppref{sec:si-vp-diagnostics}.
}

The accuracy advantage of bootstrap over both data-driven and physics-informed training is more pronounced in this larger problem. At $t=10$, bootstrap reproduces the folded phase-space structures of the reference, whereas the data-driven and PINO (GRF) predictions miss much of this detail (\figref[b]{fig:vp}). Across ten test trajectories, bootstrap maintains the lowest mean relative $L_2$ error through $t=20$ (\figref[e]{fig:vp}). At that time, the mean error is $0.557$, compared with $0.902$ for data-driven training, $1.277$ for PINO (IC) and $1.473$ for PINO (GRF). The joint error/conservation evolution trajectories also show smaller particle-number and total-energy drifts for bootstrap at $t=20$ (\figref[c,d]{fig:vp}). This advantage extends to the spatial power spectrum of total-energy density: bootstrap's spectrum-error distributions remain concentrated at lower errors at all four reported times (\figref[g]{fig:vp}).

\Figref[f]{fig:vp} reports the cost of complete $10^5$-update training runs. Bootstrap, PINO (IC) and PINO (GRF) require $16.1$, $14.8$ and $14.9$ hours, respectively. Data-driven training requires $16.8$ hours of model training plus the archived $128.4$-hour data-generation charge, giving $145.2$ hours in the plotted accounting and a $9.0\times$ cost ratio relative to bootstrap. As in the \hyperref[subsec:hw]{HW comparison}, this accounting includes both model training and numerical training-data generation. The simulation settings, the training steps selected for evaluation and the cost definition are given in \suppref{sec:si-vp-diagnostics}.

\subsection{Plasma Microturbulence}\label{subsec:5field}

We next consider a two-dimensional reduced five-field Landau-fluid model of plasma microturbulence, adapted from multiscale fluid models \cite{li2020multi,li2010multi}.
In magnetic fusion devices, microturbulence drives heat across magnetic flux surfaces and limits energy confinement.
We compare the reference solution with fields computed independently in BOUT++ from the same reduced equations (\suppfigref{fig:si-f5-bout-parity}). The coupled density, flow, magnetic and temperature fluctuations determine ion heat transport \cite{horton1999drift}. This case tests whether bootstrap training can reproduce the evolution of several coupled fields and the transport they produce, and whether the learned dynamics can support state reconstruction from sparse measurements.

\begin{figure}
    \centering
    \phantomsection\label{fig:5field-top}
    \includegraphics[width=0.95\textwidth]{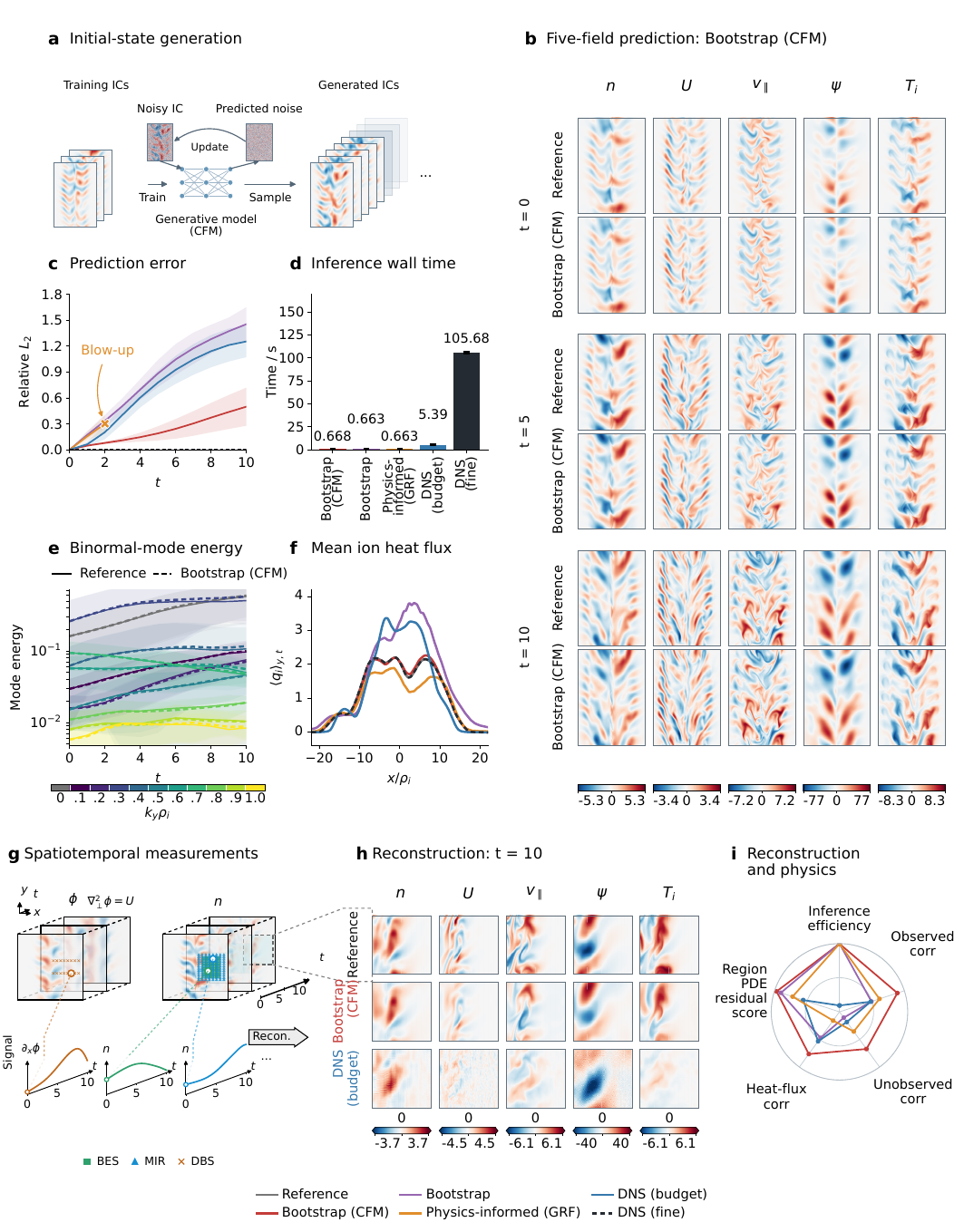}
    \caption{\textbf{Five-field prediction, transport and state reconstruction.}
    \textbf{a}, Conditional flow matching (CFM) supplies initial states for bootstrap rollouts. The diagram illustrates training and sampling of the state generator.
    \textbf{b}, Reference and Bootstrap (CFM) predictions of $(n,U,v_\parallel,\psi,T_i)$ for the first independent test trajectory at \notationrevision{rollout times $t_{\mathrm{roll}}=0,5,10$. The figure labels rollout time $t_{\mathrm{roll}}=t-250$ as $t$.}
    \textbf{c}, Mean relative $L_2$ error across ten independent test trajectories. Shading denotes one sample standard deviation. The cross marks the last in-range PINO mean.
    \textbf{d}, Wall-clock time for one trajectory prediction over ten time units on the same GPU.
    \textbf{e}, \textcolor{auditrevision}{Binormal-mode energies $E(k_y,\notationrevision{t_{\mathrm{roll}}})$, with the field combination and normalization defined in \suppref{sec:si-f5-experiments}. Solid and dashed curves show the reference and Bootstrap (CFM) predictions, respectively. Curves are averaged over the ten test trajectories in \textbf{c}.}
    \textbf{f}, \textcolor{auditrevision}{Radial ion heat-flux profile $\langle q_i\rangle_{y,\notationrevision{t_{\mathrm{roll}}}}(x)$ for the trajectory in \textbf{b}, averaged over the binormal direction and the eleven integer times $\notationrevision{t_{\mathrm{roll}}}=0,\ldots,10$, where $q_i=-\tfrac32(n+T_i)\partial_y\phi$.}
    \textbf{g}, Sparse density and $\mathbf{E}\times\mathbf{B}$-velocity measurements inspired by beam emission spectroscopy (BES), microwave imaging reflectometry (MIR) and Doppler backscattering (DBS). Diagnostic response regions are highlighted on $n$ and $\phi$ snapshots; the grey dashed box links the $\notationrevision{t_{\mathrm{roll}}}=10$ reconstruction crop to \textbf{h}.
    \textbf{h}, Selected reconstructions of all five fields in this region at $\notationrevision{t_{\mathrm{roll}}}=10$ for one case.
    \textbf{i}, Inference efficiency and reconstruction for five selected development cases.
    We average correlations across cases for diagnostic-coupled fields, unobserved fields and heat flux.
    For heat flux we use Pearson's $r$ between the reconstructed and reference time-averaged radial profiles over the interval in \textbf{f}.
    The physics score uses the mean sensor-region RMS defect across cases.
    Higher values are better.
    Bootstrap (CFM) and Bootstrap denote training with and without CFM, respectively.
    Physics-informed (GRF) uses Gaussian random-field training states.
    }
    \label{fig:5field}
\end{figure}

The model evolves the perturbed density $n$, vorticity $U=\nabla_\perp^2\phi$, parallel ion velocity $v_\parallel$, magnetic flux $\psi$ (with $A_\parallel=-\psi$), and ion temperature $T_i$:
\begin{align}
d_t n &= -\partial_y\phi - \nabla_\parallel v_\parallel + \nabla_\parallel j_\parallel + D_n\nabla_\perp^2 n,\\
d_t U &= (1+\eta_i)\,\partial_y U + \nabla_\parallel j_\parallel + D_U\nabla_\perp^2 U,\\
d_t v_\parallel &= -2\nabla_\parallel n - \nabla_\parallel T_i - \beta(2+\eta_i)\partial_y\psi + \eta_\perp\nabla_\perp^2 v_\parallel,\\
\beta\,\partial_t\psi &= \nabla_\parallel(\phi-n) + \beta\,\partial_y\psi + \eta\,j_\parallel - \sqrt{\frac{\pi m_e}{2m_i}}\,|\nabla_\parallel|(v_\parallel-j_\parallel),\\
d_t T_i &= -\eta_i\partial_y\phi - \frac{2}{3}\nabla_\parallel v_\parallel - \frac{2}{3}\sqrt{\frac{8}{\pi}}\,|\nabla_\parallel|T_i + \chi_\perp\nabla_\perp^2 T_i.
\end{align}
Here $d_t=\partial_t+\{\phi,\cdot\}$ and $j_\parallel=\nabla_\perp^2\psi$. We set $\partial_z=0$ and the externally prescribed flow $v_0(x)=0$. The parallel derivative retains the equilibrium magnetic shear, $\nabla_\parallel=\nabla_{\parallel0}=\hat{s}\lambda\,\mathrm{arcsinh}(x/\lambda)\partial_y$, and omits the magnetic-flutter contribution $-\beta\{\psi,\cdot\}$. Nonlinear $\mathbf{E}\times \mathbf{B}$ advection is retained in the density, vorticity, parallel-flow and temperature equations. The Landau closure is evaluated along the equilibrium field, with its numerical regularization specified in \suppref{sec:si-f5-experiments}. The parameters $\eta_i=L_n/L_{T_i}$ and $\beta=8\pi n_0T_{i0}/B^2$ control the temperature-gradient drive and electromagnetic coupling; $\eta$, $D_n$, $D_U$, $\eta_\perp$ and $\chi_\perp$ specify resistive and perpendicular dissipation.

We use a $512\times256$ slab grid with Dirichlet boundaries in $x$ and periodic boundaries in $y$. Length and time are normalized by $\rho_i$ and $L_n/v_{ti}$, respectively. \notationrevision{Evaluation starts from the reference state at simulation time $t=250$. We report rollout time $t_{\mathrm{roll}}=t-250$. The operator advances from $t_{\mathrm{roll}}=0$ to $10$ with step $\Delta t=0.1$.} A CFM generator fitted to a small pool of numerical states supplies starting states for the bootstrap rollouts (\figref[a]{fig:5field}). The time-step operator is trained through the physics residual. We compare this model with bootstrap training from Gaussian random fields without CFM, PINO trained without bootstrap rollouts, and coarse and fine numerical solvers. All neural operators use the same two-dimensional FNO architecture with Gaussian-masked spectral convolutions. Detailed settings are given in \suppref{sec:si-f5-experiments}.

For the first test trajectory, the bootstrap--CFM model follows the reference structures in all five fields through $\notationrevision{t_{\mathrm{roll}}}=10$ (\figref[b]{fig:5field}). Across ten independent test trajectories, its mean field-wise relative $L_2$ error at $\notationrevision{t_{\mathrm{roll}}}=10$ is $0.499$, compared with $1.455$ for bootstrap without CFM and $1.255$ for the coarse solver (\figref[c]{fig:5field}). PINO produces non-finite values on two of the ten trajectories. The ensemble-averaged binormal-mode energies track the reference over the rollout (\figref[e]{fig:5field}). For the illustrated trajectory, the resulting ion heat flux,
\begin{equation}
q_i=-\frac{3}{2}(n+T_i)\partial_y\phi,
\end{equation}
reproduces the two most prominent peaks of the reference radial profile after averaging over $y$ and the eleven integer output times (\figref[f]{fig:5field}) \cite{dorland1993gyrofluid}. Spatial heat-flux maps for all comparison methods are given in \suppfigref{fig:si-f5-local-heat-flux}.

\Figref[d]{fig:5field} compares forward-inference costs over the same ten-unit horizon. On one A100 GPU, bootstrap--CFM requires $0.668$ seconds per trajectory, compared with $5.39$ seconds for the coarse implicit solver and $105.68$ seconds for the fine RK4 solver, corresponding to $8.1\times$ and $158\times$ lower rollout times. Bootstrap without CFM and PINO have similar inference times of $0.663$ seconds. These times cover forward prediction after training. The time steps and timing intervals are given in \suppref{sec:si-f5-experiments}.

Finally, we use the learned dynamics to reconstruct plasma states from sparse synthetic measurements (\figref[g--i]{fig:5field}). Density-sensitive channels and an $\mathbf{E}\times \mathbf{B}$-velocity proxy constrain the trajectory through diagnostic response functions. With the forward model fixed, we optimize its initial state to fit these time-dependent measurements. The reconstructed trajectory then provides all five fields, including $v_\parallel$, $\psi$ and $T_i$, which are not directly observed. The selected bootstrap--CFM reconstructions recover spatial structure in the sensor region (\figref[h]{fig:5field}) and give the highest correlations for both diagnostic-coupled and unobserved fields among the compared methods (\figref[i]{fig:5field}). Their residual-derived physics scores also remain highest, connecting the reconstruction to the governing dynamics. The observation operators, reconstruction objective and metric definitions are given in \suppref{sec:si-f5-experiments}.

\subsection{5-D Gyrokinetic Simulation}\label{subsec:gk}

We next consider nonlinear electrostatic ion-temperature-gradient (ITG) turbulence in a local flux tube. The model evolves a five-dimensional ion distribution, \(f_s(\mathbf{R},v_\parallel,\mu,t)\), coupled self-consistently to the electrostatic potential, with electrons represented by an adiabatic Boltzmann response. The dynamics combine parallel streaming, magnetic drifts, gyroaveraged cross-field transport and small-scale dissipation. Starting from the prescribed initial state, the learned model advances autonomously in 360 fixed time steps of a 20-stage Runge--Kutta method (RK20) to \textcolor{black}{normalized time $t=157.758$, measured in units of $L_{\mathrm{ref}}/v_{t,\mathrm{ref}}$}. This interval covers linear instability growth, nonlinear saturation, post-peak relaxation and late nonlinear evolution.

\begin{figure}[t]
\centering
\phantomsection\label{fig:gk_turbulence-top}
\includegraphics[width=1.0\textwidth]{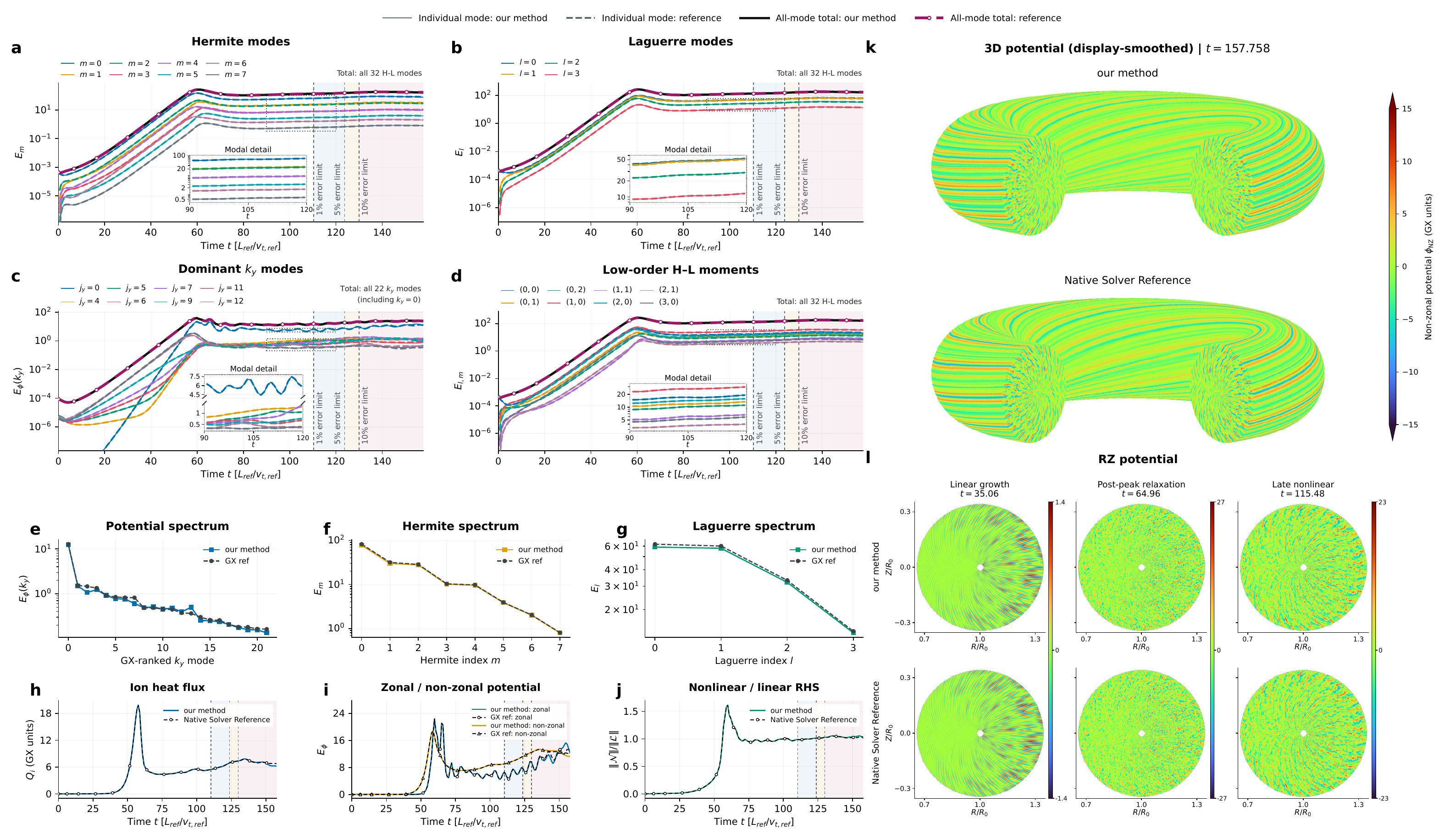} \caption{
\textbf{Autonomous RK20 prediction of five-dimensional electrostatic gyrokinetic turbulence.}
\textbf{a,b,} Time evolution of Hermite and Laguerre modal energies.
\textbf{c,} Dominant binormal Fourier-mode energies of the electrostatic potential.
\textbf{d,} Low-order Hermite--Laguerre moment energies.
\textbf{e--g,} Final-time potential, Hermite and Laguerre spectra.
\textbf{h,} Ion heat flux.
\textbf{i,} Zonal and non-zonal potential energies.
\textbf{j,} Nonlinear-to-linear RHS norm ratio.
\textbf{k,} Display-smoothed flux-tube visualizations of the non-zonal potential at $t=157.758$.
\textbf{l,} Non-zonal potential in $R$--$Z$ sections during linear growth, post-peak relaxation and late nonlinear evolution.
All panels compare the learned operator advanced with RK20 and the native GX solution advanced with a three-stage Runge--Kutta method (RK3).}
\label{fig:gk_turbulence}
\end{figure}

\begin{equation}
\begin{aligned}
&\partial_t g_s
+\left(v_\parallel\mathbf b+\mathbf v_{d,s}+\mathbf v_{E,s}\right)
 \cdot\nabla_{\mathbf R}h_s
-\frac{\mu}{m_s}\mathbf b\cdot\nabla B\,
 \partial_{v_\parallel}h_s
\\
&\qquad =
-\mathbf v_{E,s}\cdot\left.\nabla_{\mathbf R}F_{0s}\right|_{E}
+D_{\mathrm{num},s}[g_s,h_s],
\\
&h_s=g_s+\frac{q_sF_{0s}}{T_s}\langle\phi\rangle_s,
\qquad
\mathbf v_{E,s}
=\frac{\mathbf b\times\nabla\langle\phi\rangle_s}{B},
\\
&Q_\phi[\phi]=\sum_{s\in\mathrm{kin}}q_sM_{\mathrm{den},s}[g_s],
\\
&g_s
=F_{0s}\sum_{\ell=0}^{N_\ell-1}\sum_{m=0}^{N_m-1}
G_{s\ell m}(\mathbf R,t)\,
\Psi_{\ell m}(\widehat\mu_s,\widehat v_{\parallel s}).
\end{aligned}
\label{eq:gk_compact}
\end{equation}

We adopt an electrostatic $\delta f$ formulation about a Maxwellian
equilibrium $F_{0s}$. Here, $g_s$ is the evolved gyrocentre perturbation,
related to the non-Boltzmann response $h_s$ defined in Eq.~\eqref{eq:gk_compact}.
The equilibrium-gradient term drives the fluctuations, while
$D_{\mathrm{num},s}$ collects hypercollisional, hyperdiffusive and
parallel-boundary damping terms.
The quasineutrality operator $Q_\phi$ includes polarization and the
adiabatic electron response, and $M_{\mathrm{den},s}$ denotes the
gyroaveraged density moment.
Velocity space is represented using normalized Hermite--Laguerre
polynomials $\Psi_{\ell m}$, with
$\widehat v_{\parallel s}=v_\parallel/\sqrt{T_s/m_s}$ and
$\widehat\mu_s=\mu B/T_s$.
The indices $\ell$ and $m$ resolve perpendicular-energy and
parallel-velocity structure, respectively.
We evolve one kinetic ion species with
$(N_\ell,N_m)=(4,8)$ and zero physical collision frequency.
The resulting hierarchy couples phase-space transport and phase mixing
to the self-consistent electrostatic potential.
\textcolor{auditrevision}{Definitions of the reported diagnostics are given in \suppref{sec:si-gk-diagnostics}.}

\Figref{fig:gk_turbulence} compares autonomous rollouts of our learned
operator with the native GX spectral flux-tube solver.
The Hermite and Laguerre modal energies reproduce the growth, mode
ordering and post-peak evolution of the reference solution
(\figref[a,b]{fig:gk_turbulence}), resolving parallel-velocity and
magnetic-moment structure, respectively.
The dominant binormal potential modes and low-order Hermite--Laguerre
moments further track the transition from linear instability growth to
nonlinear evolution (\figref[c,d]{fig:gk_turbulence}).
The final-time spectra show close agreement across the displayed
potential and velocity-space modes
(\figref[e--g]{fig:gk_turbulence}). Beyond modal energies, the ion heat flux, zonal and non-zonal potential
energies, and nonlinear-to-linear RHS norm ratio reproduce the main
transport and dynamical trends of the reference
(\figref[h--j]{fig:gk_turbulence}).
The marked 1\%, 5\% and 10\% horizons indicate the last sampled time before the relative $L_2$ error in either the complex ion distribution $G$ or the electrostatic potential $\phi$ first exceeds the corresponding threshold. These times are $t=110.33$, $123.73$ and $129.92$, respectively.
\Figref[k]{fig:gk_turbulence} presents identically display-smoothed flux-tube views of the
final non-zonal potential, while \figref[l]{fig:gk_turbulence} compares unfiltered
$R$--$Z$ sections during linear growth, post-peak relaxation and
late nonlinear evolution. Overall, our approach achieves a speedup of at least 15$\times$ while maintaining high physical consistency, completing single-trajectory inference in under 5 seconds. Together, these results demonstrate that our method achieves near-real-time, long-horizon prediction while maintaining strong physical consistency across velocity-space dynamics, electrostatic fields, and turbulent transport.

\section{Discussion}\label{sec:discussion}
Bootstrap training combines flow matching, model-generated rollouts and equation-based supervision for learning plasma dynamics. Flow matching uses available examples to generate diverse starting fields, while model rollouts expand the training inputs across subsequent stages of evolution. The governing equations provide supervision even when the generator cannot produce accurate next-state labels. This reduces the need for expensive solver-generated training data, making neural surrogates practical for high-dimensional plasma simulation.

\textcolor{auditrevision}{In the Hasegawa--Wakatani and four-dimensional Vlasov--Poisson systems, bootstrap models contribute substantially to the observed cost--accuracy Pareto frontier, including comparisons with solver-data baselines.} In the plasma microturbulence problem, combining flow matching with bootstrap improves predictions of coupled fields and heat transport, and the trained operator supports reconstruction from sparse synthetic measurements. The five-dimensional gyrokinetic simulation reproduces the main spectral and transport trends of high-fidelity numerical simulation.
The consistent gains across FNO, CNO and U-FNO further show that bootstrap training works with different operator architectures.

However, the prediction accuracy remains subject to the numerical discretizations used for physical supervision in bootstrap training.
For kinetic transport, a high-order conservative discontinuous Galerkin discretization could reduce the error in the residual. A flux-based update could also enforce particle balance in the learned operator.
In bootstrap training, stable state rollouts are essential, as dynamical error amplification can restrict the rollout stability and quality and thus affect training coverage.
In addition to the techniques that we presented in the work, adaptive horizons and residual-based state admission offer more explicit control over the generated state distribution.
Finally, the quality and coverage of CFM-generated states depend on the available examples. Incorporating equation residuals or physical constraints into the flow matching inference process is expected to improve physical compatibility.

\section{Methods}\label{sec:methods}
\begingroup
\definecolor{methodsrevision}{RGB}{0,0,0}
\color{methodsrevision}
\hypersetup{citecolor=methodsrevision,linkcolor=methodsrevision,urlcolor=methodsrevision}

\subsection{Problem setup}\label{subsec:setup}

Bootstrap training couples the generation of training states with learning their dynamics. The model generates inputs encountered during evolution, and the governing equations supervise the predicted updates from these inputs. Expanding training coverage therefore does not require a numerical solution for the future state of every new input.

We consider the evolution equation
\begin{equation}
\partial_t u=\mathcal F(u),
\label{eq:pde_general}
\end{equation}
where $u$ denotes the physical fields or distribution function, $\mathcal F$ is the dynamical right-hand side (RHS), and boundary conditions are specified separately. \notationrevision{As in the} \hyperref[subsec:overview]{\notationrevision{Overview}}, \notationrevision{$\mathcal N_\theta$ denotes the model's one-step update over a time step $\tau$, with parameters $\theta$.} Predictions are advanced autoregressively:
\begin{equation}
\widehat u_{j+1}=\notationrevision{\mathcal N_\theta}(\widehat u_j).
\label{eq:solution_operator}
\end{equation}
We use two evolution parameterizations. The Hasegawa--Wakatani, Vlasov--Poisson and plasma microturbulence models learn finite-time-step maps, whereas \notationrevision{in the five-dimensional gyrokinetic model, $\mathcal N_\theta$ is one step of a numerical time integrator applied to the learned RHS.} Both follow the same bootstrap principle: enforce the governing equations on states visited by the model itself.

Long-horizon prediction requires the model to handle the different states that emerge from initial perturbations through nonlinear evolution. Bootstrap updates the input distribution during training and continually brings these evolving states into the training set, expanding the range of states learned alongside the range reached by prediction.

\subsection{Bootstrap training}\label{subsec:algo}

Training starts with fields drawn from a seed distribution $\mathcal P_{\mathrm{seed}}$. Model rollouts add evolved fields to the training set.

When initial conditions can be sampled directly, we use the prescribed initial-condition distribution. When initial states are drawn from a complex physical-state distribution represented by only a small set of examples, we learn a state generator using conditional flow matching (CFM)~\cite{lipman2023flow}.
CFM learns a velocity field that transports random noise to the sample distribution. Starting from Gaussian noise $z(0)$, sampling integrates
\begin{equation}
\frac{\mathrm dz}{\mathrm ds}=v_\eta(z,s),\qquad s\in[0,1],
\label{eq:cfm_sampling}
\end{equation}
to obtain a generated state $z(1)$. Here $\eta$ denotes the generator parameters, and $s$ is the artificial generation time, distinct from physical time. The generator is trained by matching the velocity along conditional paths from noise to examples, providing diverse starting fields with physical spatial structure.
Whether $\mathcal P_{\mathrm{seed}}$ is prescribed or learned with CFM, it is further expanded with rollouts of a proposal model.

For the HW, Vlasov--Poisson and five-field models, the teacher uses an exponential moving average (EMA) of the student weights. Let $\theta$ denote the student parameters and $\bar\theta$ the teacher parameters. The teacher starts from seed states and advances without gradient tracking:
\begin{equation}
u_0^{\mathrm T}\sim\mathcal P_{\mathrm{seed}},\qquad
u_{j+1}^{\mathrm T}=\notationrevision{\mathcal N_{\bar\theta}}(u_j^{\mathrm T}).
\label{eq:teacher_rollout}
\end{equation}
The replay buffer stores states visited during model rollouts.
Random sampling mixes states from different trajectories, stages of evolution and training iterations.
Reusing stored states also avoids generating a complete trajectory for every parameter update.

Training inputs mix fresh seeds with replay states:
\begin{equation}
Q_r=(1-\alpha_r)\mathcal P_{\mathrm{seed}}
+\alpha_r Q_{\mathcal B_r},
\label{eq:training_mixture}
\end{equation}
where $Q_{\mathcal B_r}$ is the empirical distribution of buffer $\mathcal B_r$ at stage $r$, and $\alpha_r$ controls the replay fraction. Seed samples maintain the constraint on the starting distribution, while replay samples train the model on evolved states.

Training begins with physics-loss warm-up on seed states before activating rollout and replay. The rollout horizon is gradually increased as training progresses, and the buffer is periodically refreshed. The EMA teacher is updated \notationrevision{with decay coefficient $\beta_{\mathrm{EMA}}$} as
\begin{equation}
\bar\theta\leftarrow\notationrevision{\beta_{\mathrm{EMA}}}\bar\theta
+(1-\notationrevision{\beta_{\mathrm{EMA}}})\theta,
\qquad 0<\notationrevision{\beta_{\mathrm{EMA}}}<1,
\label{eq:ema_teacher}
\end{equation}
which smooths parameter changes and moderates fluctuations in the generated input distribution. Training repeatedly generates states, samples replay, optimizes equation consistency and updates the proposal model. The teacher neural operator generates the student's inputs; the governing equations determine the student's optimization direction.

For a training input $u$, the model predicts $v=\notationrevision{\mathcal N_\theta}(u)$. For the HW and five-field bootstrap models, the Crank--Nicolson residual with spatially discretized right-hand side $\mathcal F_h$ is
\begin{equation}
\notationrevision{\mathcal R_\theta}(u)=\frac{v-u}{\tau}
-\frac12\left[\mathcal F_h(u)+\mathcal F_h(v)\right].
\label{eq:cn_residual}
\end{equation}
For Vlasov--Poisson, we compute $D_\tau(w)=S_\tau(w)-w$ online, where $S_\tau$ denotes one semi-Lagrangian step with Strang splitting. The residual is
\[
r_\theta(u)=(v-u)-\tfrac12\big[D_\tau(u)+\operatorname{sg}(D_\tau(v))\big].
\]
Here $\operatorname{sg}$ stops gradients. The loss is $\langle r_\theta^2\rangle/\max\{\langle D_\tau(u)^2\rangle,10^{-12}\}$, with averages over the batch and grid.
\textcolor{auditrevision}{The gyrokinetic model uses the \hyperref[par:gk-training]{instantaneous RHS objective} described below.}

\notationrevision{For example, a weighted squared-residual objective is}
\begin{equation}
\notationrevision{\mathcal L_{\mathrm{phy}}(\theta)
=\mathbb E_{u\sim Q_r}\!\left[\|\mathcal R_\theta(u)\|_W^2\right],}
\label{eq:physics_loss}
\end{equation}
where $W$ balances the scales of the physical fields. \notationrevision{The five-field models also penalize high-wavenumber residuals, large local update errors and the potential error induced by the vorticity update (\suppref{sec:si-f5-experiments}).}

In the five-field experiment, CFM generates diverse starting fields and model rollouts carry them to later times. The governing equations determine the loss at each state.

\subsection{Neural-operator architectures}\label{subsec:architecture}

Bootstrap changes how training inputs are generated and can be combined with different neural operators~\cite{lu2021learning,kovachki2023neural}. We use FNO~\cite{li2020fourier}, CNO~\cite{raonic2023convolution}, and U-FNO~\cite{wen2022ufno} backbones for the Hasegawa--Wakatani equation to test the training strategy with different spatial representations.
FNO couples fields globally through Fourier modes; CNO uses multiscale convolutions and resampling to represent spatial structure; U-FNO combines Fourier layers with U-Net branches to capture global coupling and local features. The four-dimensional Vlasov--Poisson experiment uses a four-dimensional FNO acting on spatial and velocity coordinates, with velocity coordinates supplied as input features.

The five-field plasma microturbulence model uses a residual two-dimensional FNO to predict updates to density, vorticity, parallel velocity, magnetic flux and ion temperature jointly. Spectral convolutions apply a Gaussian window within the retained frequency band, gradually attenuating modes near the truncation boundary and smoothing the high-frequency response.

The five-dimensional gyrokinetic model retains a Fourier--Hermite--Laguerre representation to describe both spatial phase and velocity-space structure. The model learns linear and nonlinear dynamical branches:
\begin{equation}
\partial_t G
=\widehat R_{\mathrm{lin},\theta}(G,\phi)
+\widehat R_{\mathrm{nl},\theta}(G,\phi),
\qquad \phi=S_{\mathrm{fld}}(G).
\label{eq:gk_learned_rhs}
\end{equation}
Here $G$ is the complex moment tensor, and $S_{\mathrm{fld}}$ computes the electrostatic potential from quasineutrality. The linear branch learns moment couplings acting on parallel-streaming, magnetic-drift, gradient-drive and dissipation features. The nonlinear branch learns Laguerre couplings while retaining the antisymmetric structure of the gyroaveraged Poisson bracket. Fourier derivatives, gyroaveraging and linked parallel boundary conditions are supplied by the discretization.

\phantomsection\label{par:gk-training}%
We fit the linear part of the gyrokinetic right-hand side in Eq.~\eqref{eq:gk_learned_rhs} on Gaussian random fields and keep it fixed. During bootstrap training, we give equal weight to the squared relative errors in the nonlinear term and its induced electrostatic potential. For the predictions in \figref{fig:gk_turbulence}, we use the initial linear fit and separately calibrate the 80 bilinear coupling coefficients against the instantaneous nonlinear term on Gaussian fields and model-generated states.

We advance $G$ with a fixed-step, 20-stage explicit Runge--Kutta method (RK20). Each update spans $17\Delta t$, where $\Delta t=0.02577751$ in normalized time units. The 360 updates cover 6,120 base intervals and require 7,200 evaluations of the learned right-hand side. At each stage, we compute $\phi$ from quasineutrality. The native GX reference uses an adaptive three-stage Runge--Kutta method (RK3). The two trajectories start from the same ion distribution and evolve independently. For a diagnostic time between RK20 updates, we advance a copy of the preceding state to that time and continue the main trajectory from the original state.

\subsection{Baselines}\label{subsec:baselines}

We distinguish the baselines by their training-input sources and supervision.

Physics-informed (IC) samples the prescribed initial-condition distribution and trains with the equation residual. It tests whether learning only on initial states is sufficient for subsequent evolution.

Physics-informed (GRF) samples an artificial Gaussian-random-field distribution. Field amplitudes, spatial correlation scales and cross-field correlations are adjusted to provide a broad range of inputs. It tests whether artificial random fields adequately cover the physical states encountered during evolution.

Solver-data baselines, labelled Data-driven, use training states generated by numerical solvers. Depending on the experiment, their objectives constrain next-state prediction error, equation consistency or both. These methods require DNS to obtain evolved training states, so we add the time spent generating these states to the time spent fitting the model. Bootstrap expands the training states through its own rollouts, reducing this numerical data-generation cost.

Fine numerical simulations provide reference evolution. The five-field experiment also includes the lower-cost numerical baseline DNS-budget, which uses a larger time step, lower precision and a limited implicit-iteration budget on the same spatial grid. This compares reducing numerical-solver cost with using a neural operator for prediction.

For the HW equation, our GPU solver uses the Arakawa bracket and finite-difference hyperdiffusion of HW2D~\cite{greif2023hw2d}, with the potential recovered by Fourier Poisson inversion. Hyperdiffusion is computed by three successive applications of the periodic, second-order centred finite-difference Laplacian, $\nabla^6=(\nabla^2)^3$, matching HW2D's default setting $N=3$.

The comparisons address two questions: whether equation supervision can replace expensive evolution labels, and whether model-generated states improve training coverage and reduce reliance on DNS for state acquisition.
Each experiment specifies the architecture, time step, number of updates and training step used for evaluation.

\subsection{Evaluation}\label{subsec:eval}

Forward evaluation starts from the same initial states and compares autonomous model rollouts with numerical references.
At each output time, we compute the Hasegawa--Wakatani relative $L_2$ error for each trajectory using the joint norm of vorticity and density.
For five-field prediction, we average the five field-wise relative $L_2$ errors within each trajectory.
We average these errors over trajectories and compute spatial correlations separately for each reported field.
Energy spectra, modal energies, particle flux, heat flux and changes in conserved quantities assess whether predictions retain multiscale structure and transport, complementing pointwise accuracy with physical statistics.

\textcolor{auditrevision}{We initialize the Vlasov--Poisson system with a mixture of two Maxwellians. Drift-velocity fluctuations are sampled from Gaussian random fields. The thermal speed is parameterized as $\notationrevision{v_{\mathrm{th}}}(\mathbf x)=\notationrevision{v_{\mathrm{th},0}}\exp[\eta_T(\mathbf x)]$, where $\notationrevision{v_{\mathrm{th},0}}>0$ and $\eta_T$ is a Gaussian random field. The corresponding temperature, $T(\mathbf x)=m \notationrevision{v_{\mathrm{th}}}^2(\mathbf x)$, is therefore positive everywhere.}

For five-field reconstruction, we fix the evolution model and estimate the initial state by solving
\begin{equation}
\min_{u_0}\left\{
\left\langle
\frac{\|\mathcal H_{k,g}(\notationrevision{\mathcal N_\theta}^{\,k}(u_0))-y_{k,g}\|_2^2}{m_g s_g^2}
\right\rangle_{k,g}
+
\left\langle
\frac{(u_{0,c}(\mathbf x)-u_{\mathrm b,c}(\mathbf x))^2}{\sigma_c^2}
\right\rangle_{c,\mathbf x}
\right\}.
\label{eq:state_reconstruction}
\end{equation}
Angle brackets denote uniform averages over the indicated indices.
At time $k$, $\mathcal H_{k,g}$ models the spatial response and sampling of the $m_g$ channels in diagnostic group $g$, with observations $y_{k,g}$ and group root-mean-square scale $s_g$.
The second term penalizes deviations from a background $u_{\mathrm b}$ estimated from the first observation frame, using the training-pool standard deviation $\sigma_c$ of each field $c$ at all grid points $\mathbf x$.
Density and $\mathbf{E}\times\mathbf{B}$-velocity channels constrain the evolving trajectory, and the learned coupled dynamics transmit these constraints to the remaining fields.
The same forward model therefore supports both prediction and reconstruction of multiple fields from local observations.
Observation operators, reconstruction optimization, trajectory selection and evaluation regions are defined in \suppref{sec:si-f5-experiments}.

For Hasegawa--Wakatani and Vlasov--Poisson, we add the time spent generating numerical training data to the model training time. For the five-field problem, we time forward prediction over a fixed physical interval after training. The corresponding time intervals and computational costs are given in \suppref{sec:si-hw-diagnostics}, \suppref{sec:si-vp-diagnostics} and \suppref{sec:si-f5-experiments}.

\endgroup

\section*{Data availability}
All data were generated by numerical simulation. The five-field conditional flow matching model used 110 states from ten trajectories. We sampled sparse observations from the simulated fields for state reconstruction. The Zenodo deposit contains the scripts and configurations for generating the reference trajectories for Figs.~2--4. For Fig.~5, it includes the initial distribution, magnetic geometry and four data files containing the modal energies, spectra, transport diagnostics and potential fields used to draw all twelve panels.

\section*{Code availability}
Editors and referees can access the source code and one trained model for each of the four plasma systems through a private Zenodo link. The archive includes instructions for training, prediction and evaluation. Additional model weights for comparisons and ablations are available from the authors through the editor during review. We will make the code public on Zenodo upon publication.

\section*{Funding Statement}
This work was supported by the Shanghai Municipal Science and Technology Major Project No. 2025SHZDZX026D02.

\section*{Acknowledgements}
\textcolor{black}{The authors appreciate Yuchen Zhou for meaningful discussions of the experimental results.}

\section*{Author contributions}
\textcolor{black}{T.W. supervised the project. R.F., T.Z., T.W. and X.D. conceived and developed the bootstrap algorithm. R.F., X.D. and T.Z. derived the theoretical results and trained the neural networks. R.F., X.D., T.Z. and H.Z. designed and carried out the numerical simulations. R.F., X.D., T.Z., H.Z., Z.W. and T.W. discussed the neural network results. All authors discussed the results and participated in the writing and revision of the article.}

\section*{Corresponding Author}
Tailin Wu (wutailin@westlake.edu.cn).

\section*{Competing interests}
\textcolor{black}{T.W. founded Uniforce AI. The authors declare no other conflicts of interest.}

\clearpage
\begin{extendeddata}[htbp]
\centering
\phantomsection\label{fig:ed-hw-architectures-top}
\includegraphics[width=\textwidth,height=0.76\textheight,keepaspectratio]{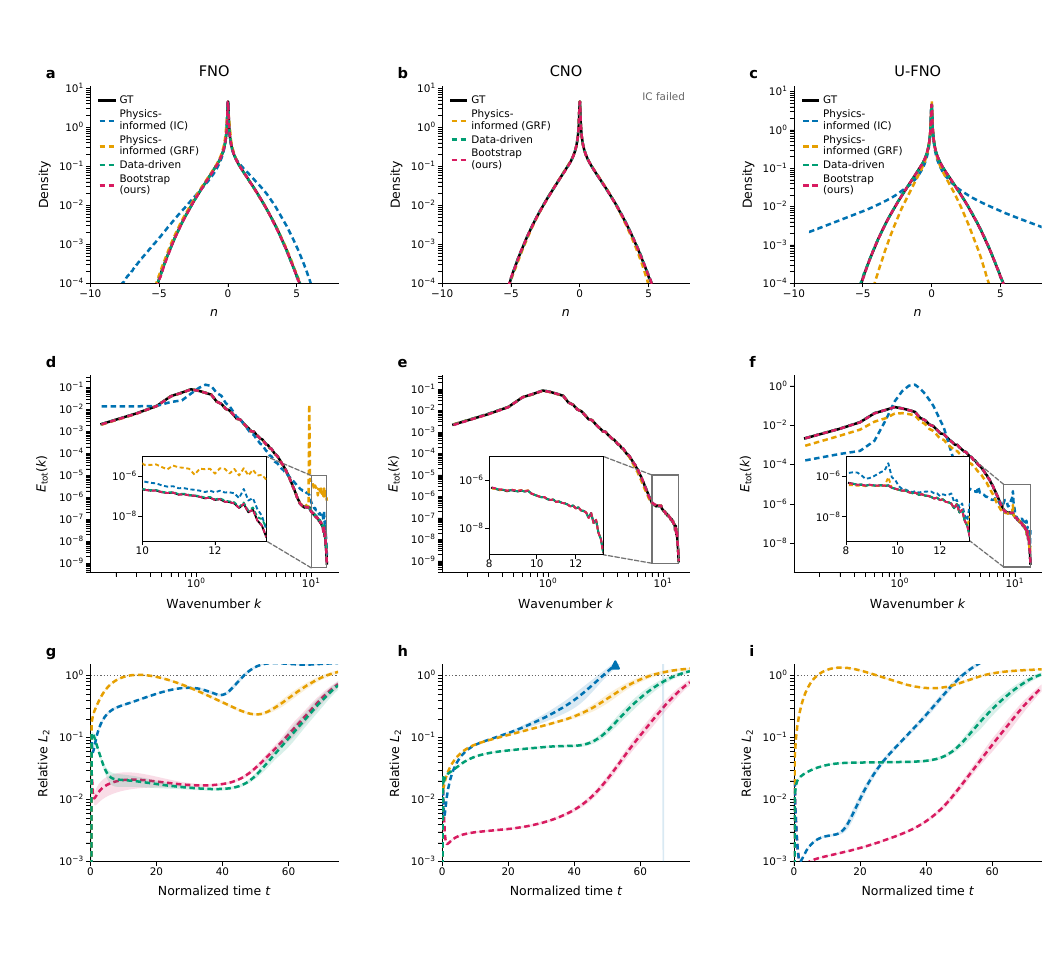}
\caption{\textbf{Hasegawa--Wakatani diagnostics across neural-operator architectures.}
\textbf{a--c}, Probability densities of the density field $n$.
\textbf{d--f}, Total energy spectra, with insets showing the high-wavenumber range.
\textbf{g--i}, Relative $L_2$ error during autonomous rollout. Curves and shading
show the trajectory mean and one population standard deviation.
Columns correspond to FNO, CNO and U-FNO, respectively. GT denotes the numerical
reference. All three architectures are evaluated on the same set of 100 test
trajectories. The CNO physics-informed spectra use the time window in which
all trajectories remain finite. Error curves are shown up to the first
non-finite result in the test cohort, subject to the displayed axis limits.
Triangles mark the last visible finite value for methods whose rollouts failed.}
\label{fig:ed-hw-architectures}
\end{extendeddata}
\clearpage

\begingroup
\footnotesize
\setlength{\tabcolsep}{4pt}
\setlength{\LTcapwidth}{\linewidth}
\renewcommand{\arraystretch}{1.13}

\begin{longtable}{@{}>{\raggedright\arraybackslash}p{0.55\linewidth}
                       >{\raggedright\arraybackslash}p{0.42\linewidth}@{}}
\caption*{{\bf Extended Data Table 1} | Physical and numerical parameters of the native GX reference simulation for nonlinear electrostatic ITG turbulence.}
\label{tab:gx_parameters}\\
\toprule
Parameter & Value \\
\midrule
\endfirsthead
\multicolumn{2}{@{}l}{\tablename~\thetable\ (continued)}\\
\toprule
Parameter & Value \\
\midrule
\endhead
\bottomrule
\endfoot

\multicolumn{2}{@{}l}{\textbf{Physical model}}\\
Gyrokinetic model & Local flux-tube, nonlinear, electrostatic $\delta f$ \\
Species & One kinetic ion species; adiabatic electrons \\
Equilibrium gradients & $L_{\mathrm{ref}}/L_{T_i}=2.49,\quad L_{\mathrm{ref}}/L_{n_i}=0.8$ \\
Temperature ratio & $T_i/T_e=1$ \\
Physical collisions & $\nu_i=0$ \\
Background $E\times B$ shear & None \\

\midrule
\multicolumn{2}{@{}l}{\textbf{Magnetic geometry}}\\
Equilibrium & Circular Miller; $r/a=0.5$ \\
Geometric parameters & $\kappa=1,\ \delta=0$; zero shaping gradients and Shafranov shift \\
Reference major radii & $R_{\mathrm{maj}}/L_{\mathrm{ref}}=R_{\mathrm{geo}}/L_{\mathrm{ref}}=2.77778$ \\
Safety factor and magnetic shear & $q=1.4,\quad\hat{s}=0.8$ \\
Parallel boundary condition & Linked (twist-and-shift); twist integer $=5$ \\

\midrule
\multicolumn{2}{@{}l}{\textbf{Spatial and velocity-space discretization}}\\
Spatial grid & $(N_x,N_y,N_z)=(192,64,24)$ \\
Perpendicular box parameters & $x_0=28.05106,\quad y_0=28.2$ \\
Parallel domain & One $2\pi$ segment; equal-arclength coordinates \\
Fourier de-aliasing & $2/3$ truncation; $127$ radial and $22$ nonnegative binormal modes \\
Velocity-space resolution & $(N_\ell,N_m)=(4,8)$; Hermite--Laguerre expansion \\
Nonlinear quadrature & $5$ Gauss--Laguerre nodes \\

\midrule
\multicolumn{2}{@{}l}{\textbf{Numerical dissipation}}\\
Hermite hypercollisions & $k_z$-dependent; coefficient $=1$, exponent $=4$ \\
Perpendicular hyperdiffusion & Coefficient $=0.05$, exponent $=2$ \\
Linked-chain end damping & $k_y\neq0$; coefficient $=0.1$, width fraction $=0.125$ \\

\midrule
\multicolumn{2}{@{}l}{\textbf{Time integration and initialization}}\\
Native GX time integrator & Adaptive three-stage Runge--Kutta (RK3) \\
Time-step control & $\mathrm{CFL}=0.9,\quad\Delta t_{\max}=0.05$ \\
Initial perturbation & Density perturbation; amplitude $=10^{-3}$, parallel mode index $=0$ \\
Reference trajectory & $6{,}120$ native steps; $0\le t\le157.758$ \\
Saved-state precision & FP32 (real and imaginary components) \\

\end{longtable}

\noindent\textit{Table note.} Lengths are normalized to $\rho_{\mathrm{ref}}$ in the perpendicular directions, and time to $L_{\mathrm{ref}}/v_{t,\mathrm{ref}}$. The parameters above describe the native GX reference. The learned operator in Fig.~5 uses 360 fixed RK20 updates, each spanning 17 base intervals. Both calculations retain numerical hypercollisions and hyperdiffusion at zero physical collision frequency.

\endgroup

\end{document}